\documentclass[11pt]{article}

\usepackage{amsmath,amsthm,amssymb}
\numberwithin{equation}{section}
\usepackage{mathrsfs}
\usepackage{array,longtable}
\usepackage{cite}
\usepackage{indentfirst}
\usepackage[colorlinks=true,linkcolor=blue,citecolor=blue,urlcolor=blue]{hyperref}

\makeatletter
\renewcommand{\eqref}[1]{\hyperref[#1]{\textup{\tagform@{\ref*{#1}}}}}
\makeatother
\newtheorem{Theorem}{Theorem}[section]
\newtheorem{lem}{Lemma}[section]
\newtheorem{Proposition}{Proposition}[section]
\newtheorem{Corollary}{Corollary}[section]
\theoremstyle{remark}
\newtheorem{Remark}{Remark}[section]

\allowdisplaybreaks

\newcommand{\F}{\mathbb{F}}

\newcommand{\Spec}{\operatorname{Spec}}

\begin{document}

\title{\Large Differential Spectra of Felke's Permutation and Related\\
APN Power Functions in Odd Characteristic}

\author{Mengyuan Li \thanks{M. Li is with the
Department of Mathematics and Statistics, South-Central Minzu University,
Wuhan 430074, China. Email:lmygqlcx@163.com.}}
\date{}
\maketitle

\begin{abstract}
\setlength{\parindent}{2em}
Let $n\ge5$ be odd, $q=3^n$ and $m=\frac{n+1}{2}$.
Felke showed that the differential uniformity of the power permutation
$P(x)=x^{\frac{q-1}{2}+3^m+1}$ over $\F_q$ is either $3$ or $4$.
In this paper, we prove that $P$ is differentially $4$-uniform and
determine the differential spectrum of $P$ and its inverse by counting
the solutions of a system of equations in four variables.
Let $\chi$ be the quadratic character of $\F_q$. Multiplying
$P^{-1}(x)$ by $\chi(x)$ gives the known almost perfect nonlinear
(APN) power function $F(x)=\chi(x)P^{-1}(x)$. In counting the
quadruples associated with $P$ and $F$, we are led to the same
system in three variables with different conditions on the quadratic
character of the third variable. We prove that the two sets of triples
have the same cardinality. It follows that $\omega_2(F)=4\omega_4(P)$,
where $\omega_i(f)$ denotes the number of $b\in\F_q$ for which
$f(x+1)-f(x)=b$ has exactly $i$ solutions. This equality also holds for
a second family of ternary APN power functions having the same spectrum
as $F$.
By counting eighth powers of relative trace $2$ in $\F_{q^2}$, we
express both frequencies in terms of a quadratic character sum
satisfying a second-order linear recurrence.

\medskip
\noindent\textbf{Keywords.} Power permutation, differential spectrum,
APN power function,quadratic character sum, relative trace.
\end{abstract}

\section{Introduction}\label{sec:intro}

Let $\F_q$ be the finite field with $q=p^n$ elements, where $p$ is a
prime and $n$ is a positive integer, and let $\F_q^*=\F_q\setminus\{0\}$.
For a function $f:\F_q\to\F_q$ and $a\in\F_q^*$, the derivative of
$f$ at $a$ is defined by $D_af(x)=f(x+a)-f(x)$. For any $b\in\F_q$,
the equation
\[
 D_af(x)=f(x+a)-f(x)=b
\]
in the variable $x\in\F_q$ is called a \emph{derivative equation} of $f$.
Here $a$ and $b$ are the input and output differences, respectively.
Let
\[
 N_f(a,b)=\bigl|\{x\in\F_q:f(x+a)-f(x)=b\}\bigr|
\]
denote its number of solutions, where $\lvert A\rvert$ denotes the
cardinality of a finite set $A$.  The differential distribution table (DDT) of
$f$ is the two-dimensional table defined by
$$\big[N_f(a,b)\big]_{a\in \F_q,b\in\F_q}, $$ and the \emph{differential uniformity} of $f$
is defined by~\cite{Nyberg1994}
\[
 \delta_f=\max_{a\in\F_q^*,\ b\in\F_q}N_f(a,b).
\]
A function $f$ is called perfect nonlinear (PN) if $\delta_f=1$
and almost perfect nonlinear (APN) if $\delta_f=2$.
For background on differential cryptanalysis,
see~\cite{BihamShamir1991}.

For $0\le i\le\delta_f$, let
\[
 \overline{\omega}_i=\bigl|\{(a,b)\in\F_q^*\times\F_q:N_f(a,b)=i\}\bigr|.
\]
The ordered sequence
$[\overline{\omega}_0,\ldots,\overline{\omega}_{\delta_f}]$
is called the \emph{differential spectrum} of $f$.
Thus $\delta_f$ gives the largest entry in the rows of the difference
distribution table corresponding to $a\ne0$, and the differential
spectrum gives the frequency of each entry in these
rows~\cite{Blondeau2010,Blondeau2011,BlondeauPerrin2014,Boura2019}.
The differential properties of functions over finite fields are also
related to sequences~\cite{Dobbertin2001},
linear codes~\cite{HellesethLiXia2025,CharpinPeng2019} and
combinatorial designs~\cite{TangDingXiong2020}.

For a power function $f(x)=x^d$ over $\F_q$, replacing $x$ by $ax$
in the derivative equation gives
\begin{equation}\label{eq:scaling}
 N_f(a,b)=N_f\!\left(1,\frac{b}{a^d}\right),\quad a\in\F_q^*.
\end{equation}
For each $a\ne0$, the mapping $b\mapsto \frac{b}{a^d}$ permutes $\F_q$.
Thus $\overline{\omega}_i=(q-1)\omega_i(f)$, where
\begin{equation}\label{eq:spectrum-definition}
 \omega_i(f)=\bigl|\{b\in\F_q:N_f(1,b)=i\}\bigr|,\qquad i\ge0.
\end{equation}
For power functions we use the normalized spectrum
$\Spec(f)=[\omega_0(f),\ldots,\omega_{\delta_f}(f)]$. We omit $f$ when there is no ambiguity. Counting first
the elements $b\in\F_q$ and then the solutions of $D_1f(x)=b$ as
$b$ runs through $\F_q$, we have
\begin{equation}\label{prodspec}
    \sum_{i=0}^{\delta_f}\omega_i=q~~\text{and}~~\sum_{i=0}^{\delta_f}i\omega_i=q.
\end{equation}
For results on the differential spectra of power
functions, see~\cite{XiaNess2024} and the references therein. For related
results on the generalized Ness--Helleseth function,
see~\cite{XiaGeneralizedNH2025}.

In some cases, changing the exponent of a power permutation gives
an APN power function. For example, Bao et al.~\cite{BaoXia2025}
determined the differential spectrum of the permutation $x^d$ over
$\F_q$, where $d=\frac{q+1}{4}$ if $q\equiv3\pmod8$ and
$d=\frac{q+1}{4}+\frac{q-1}{2}$ if $q\equiv7\pmod8$.
They investigated the derivative equation and counted the solutions
of a system of equations in four variables. Interchanging the
two congruence conditions gives the APN power functions in
$C_4$ and $C_5$ of Table~\ref{tab:apn-catalogue} for $q>7$.
Interchanging two congruence conditions also relates an APN power
function to the inverse of a permutation studied by Felke~\cite{Felke2020}.

Let $n\ge5$ be odd, $q=3^n$ and $m=\frac{n+1}{2}$.
Felke~\cite[Theorem~2.2]{Felke2020} showed that the power function
\begin{equation}\label{eq:felke}
 P(x)=x^e,\qquad e=\frac{q-1}{2}+3^m+1,
\end{equation}
is a permutation of $\F_q$ with inverse
\begin{equation}\label{eq:swapped}
 G(x)=x^{d'},\qquad
 d'=\begin{cases}
 \dfrac{3^m-1}{2},&n\equiv1\pmod4,\\[6pt]
 \dfrac{3^m-1}{2}+\dfrac{q-1}{2},&n\equiv3\pmod4.
 \end{cases}
\end{equation}
He also proved that the differential uniformity of $P$ is either
$3$ or $4$. For odd $n>1$, he asked for its exact
value~\cite[p.~855]{Felke2020}.
For primes $p\equiv1\pmod4$ and odd $n$,
Fan~\cite[Section~8]{Fan2026} expressed the differential spectrum
of $x^{\frac{p^n-1}{2}+p^m+1}$ over $\F_{p^n}$ in terms of character sums.
In characteristic three, Yan, Tang and Zhou~\cite[Section~6]{YanTangZhou2026}
asked whether their method could be used to determine the differential
spectrum of $P$.

In this paper, we show that $P$ is differentially $4$-uniform for
every odd $n\ge5$ and determine the differential spectrum of $P$.
Throughout the paper, $\chi$ denotes the quadratic character of the
finite field under consideration, with $\chi(0)=0$.

\begin{Theorem}\label{thm:felke}
Let $n\ge5$ be odd, $q=3^n$ and $m=\frac{n+1}{2}$.
Let $P(x)=x^{\frac{q-1}{2}+3^m+1}$ be Felke's permutation of
$\F_q$ and let $G=P^{-1}$. For the quadratic character $\chi$ of
$\F_q$ with $\chi(0)=0$, put
\begin{equation}\label{eq:S-definition}
 S_n=\sum_{x\in\F_{3^n}}\chi(x^3+x^2-x).
\end{equation}
Then $P$ and $G$ are differentially $4$-uniform and have the
same normalized differential spectrum
\begin{equation}\label{eq:felke-spectrum}
 \Spec(P)=\Spec(G)=
 \left[\frac{9q+2S_n+1}{16},\,0,\,
       \frac{3q-2S_n-5}{8},\,1,\,\frac{q+2S_n-7}{16}\right].
\end{equation}
For $f=P$ or $G$, the entries of $\Spec(f)$ give, in order,
the numbers of $b\in\F_q$ for which $f(x+1)-f(x)=b$ has exactly
$0$, $1$, $2$, $3$ or $4$ solutions in $\F_q$.
\end{Theorem}

\begin{Remark}\label{rem:n-three}
For $n=3$, the exponent in~\eqref{eq:felke} is $23$. A direct
computation for $P(x)=x^{23}$ over $\F_{27}$ gives
$\Spec(P)=[14,0,12,1]$. Thus the differential uniformity of $P$
is $3$ in this case.
\end{Remark}

For odd $n\ge5$, we first show that $N_P(1,1)=3$ and
$N_P(1,b)\in\{0,2,4\}$ for $b\ne1$.
By~\eqref{prodspec}, it then suffices to determine the second
moment. The main step is to evaluate $N_4(P)$, the number of
solutions of a system of equations in four variables. After changing
the signs of the second and fourth coordinates, we first consider
the solutions with three nonzero squares and one nonsquare.
Dividing the three squares by the negative of the nonsquare gives
a system in three variables. The case of one nonzero square and
three nonsquares follows by negating all four coordinates.
When the first two variables are nonzero squares, we show that the
number of solutions is the same whether the third is a nonzero square
or a nonsquare.

The count for a square third coordinate occurs in $N_4(P)$.
The count for a nonsquare third coordinate occurs in $N_4(F)$,
where $F(x)=\chi(x)G(x)$. As observed by
Felke~\cite[Section~2]{Felke2020}, interchanging the two conditions
on $n$ in~\eqref{eq:swapped} gives this APN power function.
It belongs to the first of the two families studied by Dobbertin
et al.~\cite[Theorems~2.1 and~2.2]{Dobbertin2003}, which corresponds
to $C_8$ and $C_9$ in Table~\ref{tab:apn-catalogue}.
Comparing the second moments of $F$ and $P$, we obtain
\[
 \omega_2(F)=4\omega_4(P).
\]

Fan~\cite[Theorem~6.1]{Fan2026} determined the differential spectra
of both families and showed that they coincide over the same field.
Hence the above relation holds for the second family as well.
Yan, Tang and Zhou~\cite[Theorem~4.3]{YanTangZhou2026} also determined
the spectrum of this family, namely $C_{10}$ and $C_{11}$.
For these two classes they showed that $\omega_2$ is four times
$\omega_4(f)$, where $f(x)=x^{\frac{q+7}{2}}$~\cite[Section~5]{YanTangZhou2026}.

In Section~\ref{sec:prelim}, we recall the second moment identity
and give a recurrence for $S_n$. Section~\ref{sec:felke} is devoted
to the proof of Theorem~\ref{thm:felke}. In Section~\ref{sec:spectrum},
we relate the spectra of the two APN families to that of $P$ and
summarize the differential spectra of the fifteen classes of APN power
functions listed in~\cite[Table~1]{BudaghyanPal2025}.

\newpage
\section{Preliminaries}\label{sec:prelim}

We first recall the second moment identity for power functions.

\begin{lem}[{\cite[Lemma~1]{YanMesnagerTan2024}}]
\label{lem:second-moment}
Let $F(x)=x^d$ be a power function over $\F_q$ with differential
uniformity $\delta_F$. For $0\le i\le\delta_F$, let $\omega_i$ be
the number of $b\in\F_q$ for which $F(x+1)-F(x)=b$ has exactly
$i$ solutions in $\F_q$. Let $N_4$ denote the number of ordered
quadruples $(x_1,x_2,x_3,x_4)\in\F_q^4$ satisfying
\begin{equation}\label{fourveq}
    \begin{cases}
x_1-x_2+x_3-x_4=0,\\
x_1^d-x_2^d+x_3^d-x_4^d=0.
\end{cases}
\end{equation}
Then
\[
    \sum_{i=0}^{\delta_F} i^2\omega_i
    = \frac{N_4-q^2}{q-1}.
\]
\end{lem}

We write $N_4(F)$ when the function needs to be specified.
To see why the second moment occurs, set $a=x_1-x_2=x_4-x_3$ in
\eqref{fourveq}. There are $q^2$ solutions with $a=0$. For a fixed
$a\ne0$, the two ordered pairs $(x_1,x_2)$ and $(x_4,x_3)$ have the
same output difference. Hence, by~\eqref{eq:scaling},
\[
 N_4(F)=q^2+\sum_{a\in\F_q^*}\sum_{b\in\F_q}N_F(a,b)^2
       =q^2+(q-1)\sum_{i=0}^{\delta_F}i^2\omega_i(F).
\]

We use quadratic characters to distinguish the solutions of
\eqref{fourveq} according to their coordinates. Let $q$ be odd
and let $\chi$ be the quadratic character of $\F_q$, with $\chi(0)=0$.
For $a,b,c\in\F_q$ with $a\ne0$, we have
\begin{equation}\label{eq:basic-sums}
 \sum_{x\in\F_q}\chi(x)=0,\qquad
 \sum_{x\in\F_q}\chi(ax^2+bx+c)=
 \begin{cases}
 -\chi(a),&b^2-4ac\ne0,\\
 (q-1)\chi(a),&b^2-4ac=0.
 \end{cases}
\end{equation}
The first identity follows from character orthogonality. For the
second identity, see~\cite[Lemma~1]{XiaNess2024}.
In particular, $\sum_{x\in\F_q}\chi(x(x-1))=-1$.
For every $a\in\F_q$, the number of solutions of $y^2=a$ in $\F_q$ is
\begin{equation}\label{eq:square-root-count}
 \bigl|\{y\in\F_q:y^2=a\}\bigr|=1+\chi(a).
\end{equation}

We next derive a recurrence for the sum $S_n$ in
Theorem~\ref{thm:felke}, using~\eqref{eq:S-definition} for every
positive integer $n$. For this purpose, we express $S_n$ as
a Kloosterman sum. We obtain the following identity by counting
the rational points on an elliptic curve in two ways. For the
relation between point counts and quadratic character sums,
see~\cite[Chapter~V]{Silverman2009}.

\begin{lem}\label{lem:moisio}
Let $q=3^n$, $n\ge1$, and let $\chi$ and $\psi_n$ be the quadratic
character and the canonical additive character of $\F_q$, respectively,
where $\chi(0)=0$. For $a\in\F_q^*$, define the Kloosterman sum
\begin{equation}\label{eq:kloosterman-definition}
 \mathcal K_n(a)=\sum_{u\in\F_{3^n}^*}
     \psi_n\!\left(u+\frac{a}{u}\right).
\end{equation}
Then
\begin{equation}\label{eq:moisio-character-sum}
 \sum_{x\in\F_q}\chi(x^3+x^2-a)=\mathcal K_n(a).
\end{equation}
\end{lem}
\begin{proof}
Let $E_a$ be the elliptic curve $y^2=x^3+x^2-a$ over $\F_q$.
By~\cite[Lemmas~8.1 and~8.2]{Moisio2008}, its number of
$\F_q$-rational points, including the point at infinity, is
$q+1+\mathcal K_n(a)$. On the other hand,
\eqref{eq:square-root-count} gives
\[
\begin{aligned}
 q+1+\mathcal K_n(a)
 &=|E_a(\F_q)|\\
 &=1+\sum_{x\in\F_q}\bigl(1+\chi(x^3+x^2-a)\bigr)\\
 &=q+1+\sum_{x\in\F_q}\chi(x^3+x^2-a).
\end{aligned}
\]
Subtracting $q+1$ proves the identity.
\end{proof}

\begin{lem}[Carlitz~{\cite[Eq.~(5.7)]{Carlitz1969}}]\label{lem:carlitz}
Let $a\in\F_3^*$ and put $\mathcal K_0(a)=-2$. For $r\ge1$, write
$\mathcal K_r(a)=\sum_{u\in\F_{3^r}^*}\psi_r\!\left(u+\frac{a}{u}\right)$,
where $\psi_r$ is the canonical additive character of $\F_{3^r}$.
Then the Kloosterman sums in~\eqref{eq:kloosterman-definition} satisfy
\begin{equation}\label{eq:carlitz-recurrence}
 \mathcal K_{r+2}(a)+\mathcal K_1(a)\mathcal K_{r+1}(a)
 +3\mathcal K_r(a)=0,\qquad r\ge0.
\end{equation}
\end{lem}

To apply Lemma~\ref{lem:carlitz} to $S_n$, we first put $x=t-1$
in~\eqref{eq:S-definition}. Since the characteristic is three, we have
\[
\begin{aligned}
 S_n&=\sum_{x\in\F_{3^n}}\chi(x^3+x^2-x)\\
    &=\sum_{t\in\F_{3^n}}
       \chi\bigl((t-1)^3+(t-1)^2-(t-1)\bigr)\\
    &=\sum_{t\in\F_{3^n}}\chi(t^3+t^2+1).
\end{aligned}
\]
By Lemma~\ref{lem:moisio} with $a=-1$, we have
\begin{equation}\label{eq:S-kloosterman}
 S_n=\mathcal K_n(-1).
\end{equation}

Yan, Tang and Zhou~\cite[Section~2]{YanTangZhou2026} derived a
recurrence for $S_n$ from the number of rational points on an
elliptic curve. They denote this sum by $\Gamma_{3,n}$. We give
a proof using Kloosterman sums.

\begin{lem}\label{lem:recurrence}
For each $n\ge1$, let $S_n=\sum_{x\in\F_{3^n}}\chi(x^3+x^2-x)$,
where $\chi$ is the quadratic character of $\F_{3^n}$ with
$\chi(0)=0$. Then
\[
 S_1=S_2=2,\qquad S_n=-2S_{n-1}-3S_{n-2}\quad(n\ge3).
\]
Moreover, for every $n\ge1$,
\begin{equation}\label{eq:S-bound}
 |S_n|\le 2\sqrt{3^n}.
\end{equation}
\end{lem}
\begin{proof}
For $u\in\F_3^*$, we have $u-u^{-1}=0$. Hence
\[
 \mathcal K_1(-1)=\sum_{u\in\F_3^*}\psi_1(u-u^{-1})=2.
\]
Since $\mathcal K_0(-1)=-2$, Lemma~\ref{lem:carlitz} yields
\[
 \mathcal K_2(-1)=-\mathcal K_1(-1)^2-3\mathcal K_0(-1)
                 =-4+6=2
\]
and
\[
 \mathcal K_{r+2}(-1)=-2\mathcal K_{r+1}(-1)-3\mathcal K_r(-1),
 \qquad r\ge0.
\]
By~\eqref{eq:S-kloosterman}, this gives the stated initial values
and recurrence for $S_n$. Let $\alpha$ and $\overline{\alpha}$ be
the two complex roots of $X^2+2X+3$. Since
$\alpha+\overline{\alpha}=-2$ and $\alpha\overline{\alpha}=3$,
the sequence $-(\alpha^n+\overline{\alpha}^{\,n})$ has the same
initial values and satisfies the same recurrence. Thus
\[
 S_n=-\bigl(\alpha^n+\overline{\alpha}^{\,n}\bigr).
\]
The bound follows from $|\alpha|=|\overline{\alpha}|=\sqrt{3}$.
\end{proof}

The recurrence gives a convenient way of computing the entries
in Theorem~\ref{thm:felke}. We shall use the bound~\eqref{eq:S-bound}
to show that $\omega_4(P)>0$.

We conclude this section with some properties of the exponent
$3^m+1$ occurring in~\eqref{eq:felke}. Let $n>1$ be odd, $q=3^n$,
$m=\frac{n+1}{2}$ and $s=3^m$. Then $\chi(-1)=-1$ and
\begin{equation}\label{eq:gcd-relations}
 \gcd(s-1,q-1)=\gcd(s+1,q-1)=2.
\end{equation}
This follows from $\gcd(m,n)=\gcd(2m,n)=1$. Since $s^2=3q$, we have
\begin{equation}\label{eq:frobenius-relation}
 x^{s^2}=x^3\qquad(x\in\F_q).
\end{equation}

\begin{lem}\label{lem:algebra}
Let $n>1$ be odd, $q=3^n$ and $s=3^{\frac{n+1}{2}}$. Let $U$ be
the set of nonzero squares in $\F_q$. For $x,a,b\in\F_q$, put
\[
 L(x)=x^s+x,\qquad Q(x)=x^{s+1},\qquad \beta(a,b)=a^sb+ab^s.
\]
Then the following statements hold.
\begin{enumerate}
\renewcommand{\labelenumi}{(\roman{enumi})}
\item The map $x\mapsto L(x)$ is a permutation of $\F_q$.
\item The map $x\mapsto Q(x)$ is a two-to-one surjection from $\F_q^*$ onto $U$.
\item For any $a,b\in\F_q$, we have $\beta(a,b)=0$ if and only if $ab=0$.
\end{enumerate}
\end{lem}
\nopagebreak[4]
\begin{proof}
Since $(a+b)^s=a^s+b^s$, the map $L$ is additive and we have
\begin{equation}\label{eq:polarization}
 Q(a+b)=Q(a)+Q(b)+\beta(a,b),\qquad \beta(a,1)=L(a).
\end{equation}
(i) To prove that $L$ is a permutation, it suffices to show that
its kernel is $\{0\}$. Suppose that $L(x)=0$ for some $x\ne0$.
Then
\[
 x^{s-1}=-1.
\]
Since $s-1$ is even, this contradicts the fact that $-1$ is a
nonsquare for odd $n$. Thus $L$ is a permutation of $\F_q$.

(ii) The map $Q:x\mapsto x^{s+1}$ is a homomorphism of the cyclic group
$\F_q^*$. By~\eqref{eq:gcd-relations}, its kernel has
$\gcd(s+1,q-1)=2$ elements, namely $1$ and $-1$.
Hence its image has $\frac{q-1}{2}$ elements. Since $s+1$ is
even, every element in the image is a nonzero square.
Thus the image is exactly $U$. Each element of $U$ has exactly two
preimages under $Q(x)$. 

(iii) If $ab=0$, then $\beta(a,b)=0$ by definition.
Conversely, suppose $\beta(a,b)=0$ with $a,b\ne0$.
Dividing $a^sb+ab^s=0$ by $ab^s$ gives
\[
 \left(\frac{a}{b}\right)^{s-1}=-1.
\]
This is impossible because the left-hand side is a square and
the right-hand side is a nonsquare. Thus $\beta(a,b)=0$ implies $ab=0$.

\end{proof}

\section{The Differential Spectrum of Felke's Permutation}\label{sec:felke}

Let $n\ge5$ be odd, $q=3^n$, $m=\frac{n+1}{2}$ and $s=3^m$.
We use $U$, $L$, $Q$ and $\beta$ as in Section~\ref{sec:prelim}.
Since $\chi(x)=x^{\frac{q-1}{2}}$ in $\F_q$, we have
\[
 P(x)=\chi(x)Q(x),\qquad Q(x)=x^{s+1}.
\]
Here and below we identify the character values $0,1,-1$ with
the corresponding field elements in equations over $\F_q$.
For $n\equiv1\pmod4$, $m$ is odd and $\frac{s-1}{2}$ is odd.
For $n\equiv3\pmod4$, $m$ is even and $\frac{s-1}{2}$ is even,
whereas $\frac{q-1}{2}$ is odd. Thus $d'$ in~\eqref{eq:swapped}
is odd in both cases. Since $s+1$ is even and $s^2=3q$, we have
\[
 d'e\equiv\frac{q-1}{2}+\frac{s^2-1}{2}
    =2(q-1)+1\equiv1\pmod{q-1}.
\]
Thus $G$ is the inverse of $P$. For $b\in\F_q^*$, the substitution
$y=G(x)$ transforms $G(x+1)-G(x)=b$ into $P(y+b)-P(y)=1$.
By~\eqref{eq:scaling},
\[
 N_G(1,b)=N_P(b,1)=N_P(1,b^{-e}).
\]
As $b\mapsto b^{-e}$ permutes $\F_q^*$ and
$N_G(1,0)=N_P(1,0)=0$, we have $\Spec(G)=\Spec(P)$.
It remains to determine the spectrum of $P$. We first show that $b=1$ is the only value for which
$P(x+1)-P(x)=b$ has an odd number of solutions. We then use the second moment to find the remaining
frequencies.

\subsection{The number of solutions of the derivative equation}\label{subsec:derivative}

The following lemma rules out one case in the derivative equation
and will also be used to count quadruples in Section~\ref{subsec:quadruples}.

\begin{lem}\label{lem:felke-squares}
Let $q=3^n$ with $n\ge5$ odd, $s=3^{\frac{n+1}{2}}$ and
$Q(x)=x^{s+1}$. Let $\chi$ be the quadratic character of $\F_q$
with $\chi(0)=0$. There is no pair $(t,r)\in\F_q^2$ satisfying
\begin{equation}\label{eq:felke-squares}
 Q(t)+Q(r)=1,\qquad \chi(1-t^2)=\chi(1-r^2)\in\{1,-1\}.
\end{equation}
\end{lem}
\begin{proof}
Suppose that~\eqref{eq:felke-squares} holds.
If $t=0$, then $Q(r)=1$, whence $r=\pm1$
by~\eqref{eq:gcd-relations}, a contradiction. Similarly, $r\ne0$.

Raising $Q(t)+Q(r)=1$ to the $s$th power
and using~\eqref{eq:frobenius-relation}, we obtain
\[
 1=Q(t)^s+Q(r)^s=t^2Q(t)+r^2Q(r).
\]
Subtracting this equality from $Q(t)+Q(r)=1$ gives
\[
 (1-t^2)Q(t)=-(1-r^2)Q(r).
\]
Both $Q(t)$ and $Q(r)$ are nonzero squares. The two sides
therefore have opposite quadratic characters, a contradiction.
\end{proof}

We now consider the derivative equation
\begin{equation}\label{eq:felke-derivative}
 P(x+1)-P(x)=b,\qquad b\in\F_q.
\end{equation}

\begin{Proposition}\label{prop:derivative}
Let $q=3^n$ with $n\ge5$ odd, $s=3^{\frac{n+1}{2}}$ and
$P(x)=x^{\frac{q-1}{2}+s+1}$. For $b\in\F_q$, let $N_P(1,b)$
denote the number of solutions of $P(x+1)-P(x)=b$ in $\F_q$.
Then $N_P(1,1)=3$ and $N_P(1,b)\in\{0,2,4\}$ for $b\ne1$.
In particular, writing $\omega_i(P)$ for the number of values
of $b$ for which $N_P(1,b)=i$, we have
\begin{equation}\label{eq:felke-odd-entries}
 \omega_1(P)=0,\qquad \omega_3(P)=1.
\end{equation}
\end{Proposition}
\begin{proof}
Put $x=t+1$. Then $x+1=t-1$ since the characteristic is three.
For $t\ne\pm1$, put $\varepsilon=\chi(t-1)$. By~\eqref{eq:polarization},
\[
 P(t-1)-P(t+1)=
 \begin{cases}
 \varepsilon L(t),&\chi(t+1)=\varepsilon,\\
 -\varepsilon(1+Q(t)),&\chi(t+1)=-\varepsilon.
 \end{cases}
\]
In the first case, each choice of $\varepsilon$ gives at most one
solution by Lemma~\ref{lem:algebra}(i). In the second case, we have
$\chi(1-t^2)=1$. If both signs occurred for the same $b$, there
would be $t,r\in\F_q$ such that
\[
 -(1+Q(t))=b=1+Q(r),\qquad \chi(1-t^2)=\chi(1-r^2)=1.
\]
Then $Q(t)+Q(r)=-2=1$, contrary to Lemma~\ref{lem:felke-squares}.
Hence only one sign can occur. There are at most two solutions
for this sign by Lemma~\ref{lem:algebra}(ii) and the fact that
$Q(t)=0$ has only the solution $t=0$.

The two values $t=\pm1$ give $b=1$. For $b=1$, the first case requires
$L(t)=\pm1$, whose only solutions are $t=\mp1$. In the second case
$Q(t)=0$ or $1$. The only remaining value is $t=0$, which gives
$b=1$. Thus the three solutions are $x=0,1,-1$.
For $b\ne1$ there are at most four solutions. Since $P$ is odd,
$x$ and $-x-1$ give the same value of $b$. The only fixed point
of $x\mapsto-x-1$ is $x=1$, which gives $b=1$. This proves the
assertion.
\end{proof}

By~\eqref{eq:felke-odd-entries}, it remains to determine
$\omega_0(P)$, $\omega_2(P)$ and $\omega_4(P)$. The identities
in~\eqref{prodspec} give two linear equations in these frequencies.
To obtain the third equation, we use Lemma~\ref{lem:second-moment}. We therefore need
the number $N_4(P)$ of solutions of~\eqref{fourveq}
with $d$ replaced by $e$.

\subsection{Reduction of the four-variable system to a system in three variables}\label{subsec:system}

Replacing $x_2$ and $x_4$ by their negatives in~\eqref{fourveq}
and using $P(-x)=-P(x)$, we see that $N_4(P)$ is the number
of ordered quadruples in $\F_q^4$ satisfying
\begin{equation}\label{eq:felke-system}
 \begin{cases}
 x_1+x_2+x_3+x_4=0,\\
 \chi(x_1)Q(x_1)+\chi(x_2)Q(x_2)+\chi(x_3)Q(x_3)+\chi(x_4)Q(x_4)=0.
 \end{cases}
\end{equation}
We first consider the solutions with three squares and one
nonsquare, since this is the only case that requires a character
sum. We shall return to the other cases in
Section~\ref{subsec:quadruples}. Suppose that $x_1,x_2,x_3\in U$
and that $x_4$ is a nonsquare. Dividing the first equation by
$-x_4\in U$ and the second by $Q(-x_4)$, we obtain a triple
$(u,v,w)\in U^3$ belonging to the set
\[
 \Omega=\{(u,v,w)\in(\F_q^*)^3:
 u+v+w=1,\ Q(u)+Q(v)+Q(w)=1\}.
\]
We wish to determine $|\Omega\cap U^3|$. To this end, we fix the
conditions $u,v\in U$ and separate the triples according as $w$ is
a square or a nonsquare. We shall compute the sum of the two counts
and then show that their difference is zero.

For the application in Section~\ref{subsec:consequences}, we write the
count for nonsquare $w$ in another form.

\begin{lem}\label{lem:felke-triples}
Let $q=3^n$ with $n\ge5$ odd and put $s=3^{\frac{n+1}{2}}$,
$L(x)=x^s+x$ and $Q(x)=x^{s+1}$. Let $\chi$ be the quadratic
character of $\F_q$ with $\chi(0)=0$ and let $U$ be the set of
nonzero squares in $\F_q$. Let $\Omega$ consist of the triples
$(u,v,w)\in(\F_q^*)^3$ satisfying
$u+v+w=1$ and $Q(u)+Q(v)+Q(w)=1$.
Let $B$ denote the number of ordered triples satisfying
\begin{equation}\label{eq:B-system}
 \begin{cases}
  u-v+w=1,\\
  Q(u)-Q(v)-Q(w)=1,
 \end{cases}
 \qquad u,v,w\in U.
\end{equation}
Then $B$ is also the number of triples $(u,v,w)\in\Omega$
with $u,v\in U$ and $\chi(w)=-1$. Moreover,
\begin{equation}\label{eq:omega-identity}
 4\bigl(B+|\Omega\cap U^3|\bigr)
 =q-5+2\sum_{h\in\F_q}\chi\bigl(L(h)h(h+1)\bigr).
\end{equation}
\end{lem}
\nopagebreak[4]
\begin{proof}
Write $(a,b,c)$ for a solution of~\eqref{eq:B-system} in $U^3$.
Dividing $a-b+c=1$ by $a$ and $Q(a)-Q(b)-Q(c)=1$ by $Q(a)$,
we obtain
\[
 (u,v,w)=\left(\frac{1}{a},\frac{b}{a},-\frac{c}{a}\right)\in\Omega,
 \qquad u,v\in U,\quad \chi(w)=-1.
\]
Here we have used $Q(-c)=Q(c)$ and $\chi(-1)=-1$.
Conversely, each such triple gives a unique solution of~\eqref{eq:B-system}
by
\[
 (a,b,c)=\left(\frac{1}{u},\frac{v}{u},-\frac{w}{u}\right).
\]
Thus $\Omega$ contains $B$ triples with $u,v\in U$ and $\chi(w)=-1$.
Counting all triples with $u,v\in U$, irrespective of $\chi(w)$, gives
\begin{equation}\label{eq:felke-two-squares}
 4\bigl(B+|\Omega\cap U^3|\bigr)
 =\sum_{(u,v,w)\in\Omega}(1+\chi(u))(1+\chi(v)).
\end{equation}

To determine the size of $\Omega$, observe that $w=1$ implies
$v=-u$ and $2Q(u)=0$, contrary to $u\ne0$. Put
\[
 h=\frac{1}{w-1},\qquad t=h(u-v).
\]
Since $u+v=1-w$, we have
\[
 u=\frac{1-t}{h},\qquad v=\frac{1+t}{h},\qquad w=\frac{h+1}{h}.
\]
Multiplying $Q(u)+Q(v)+Q(w)=1$ by $Q(h)$ and
using~\eqref{eq:polarization}, we obtain
\[
 Q(h)=Q(1-t)+Q(1+t)+Q(h+1)=Q(h)+L(h)-Q(t).
\]
Hence $L(h)=Q(t)$. By Lemma~\ref{lem:algebra}, each $t\in\F_q$
determines a unique $h$. We have $h=0$ precisely when $t=0$,
and $h=-1$ precisely when $t=\pm1$, since $L(-1)=1$.
The above substitutions therefore give a bijection from
$\F_q\setminus\{0,1,-1\}$ onto $\Omega$. In particular,
$|\Omega|=q-3$.

Since $uv=\frac{1-t^2}{h^2}$ and
$\chi(1-\frac{1}{t^2})=-\chi(1-t^2)$ for $t\ne0$, replacing $t$
by $\frac{1}{t}$ gives
\[
 \sum_{(u,v,w)\in\Omega}\chi(uv)
 =\sum_{t\in\F_q\setminus\{0,1,-1\}}\chi(1-t^2)
 =-\sum_{t\in\F_q\setminus\{0,1,-1\}}\chi(1-t^2)=0.
\]
By Lemma~\ref{lem:algebra}(ii), $Q(t)=L(h)$ has $1+\chi(L(h))$
solutions for $h\ne0$. This also holds for $h=0$, when $t=0$ is
the only solution. Since the terms at $h=0,-1$ vanish, we obtain
by~\eqref{eq:basic-sums}
\[
 \sum_{(u,v,w)\in\Omega}\chi(w)
 =\sum_{h\in\F_q}\bigl(1+\chi(L(h))\bigr)\chi(h(h+1))
 =-1+\sum_{h\in\F_q}\chi\bigl(L(h)h(h+1)\bigr).
\]
By symmetry, summing $\chi(u)$ or $\chi(v)$ over $\Omega$ gives
the same value. Substituting these sums and $|\Omega|=q-3$
into~\eqref{eq:felke-two-squares} proves~\eqref{eq:omega-identity}.
\end{proof}

To obtain the difference of the two counts, we multiply the summand
in~\eqref{eq:felke-two-squares} by $\chi(w)$. Each triple with
$u,v\in U$ now contributes $4$ or $-4$ according as $w$ is a square
or a nonsquare.

\begin{lem}\label{lem:equal-counts}
Let $q=3^n$ with $n\ge5$ odd and put $s=3^{\frac{n+1}{2}}$,
$L(x)=x^s+x$ and $Q(x)=x^{s+1}$. Let $\chi$ be the quadratic
character of $\F_q$ with $\chi(0)=0$ and let $U$ be the set of
nonzero squares in $\F_q$. Put
\[
 \Omega=\{(u,v,w)\in(\F_q^*)^3:
           u+v+w=1,\ Q(u)+Q(v)+Q(w)=1\}.
\]
Let $B$ count the triples $(a,b,c)\in U^3$ satisfying
$a-b+c=1$ and $Q(a)-Q(b)-Q(c)=1$. If
\[
 K_n=\sum_{h\in\F_q}\chi\bigl(L(h)(h-1)\bigr),
\]
then
\begin{equation}\label{eq:B-K}
 |\Omega\cap U^3|=B,\qquad 8B=q-5+2K_n.
\end{equation}
\end{lem}
\begin{proof}
By Lemma~\ref{lem:felke-triples}, $B$ counts the triples
$(u,v,w)\in\Omega$ for which $u,v\in U$ and $\chi(w)=-1$. Hence
\begin{align*}
 4\bigl(|\Omega\cap U^3|-B\bigr)
 &=\sum_{(u,v,w)\in\Omega}(1+\chi(u))(1+\chi(v))\chi(w)\\
 &=\sum_{(u,v,w)\in\Omega}\chi(w)
   +\sum_{(u,v,w)\in\Omega}\chi(uvw),
\end{align*}
where the last equality follows from the symmetry of $\Omega$ and
$\sum_{(u,v,w)\in\Omega}\chi(uv)=0$.

To express the first sum in terms of $K_n$, we use the change
of variable in~\cite[Lemma~6.16]{Fan2026}. Indeed, putting
$h=-\frac{1}{z}$ in the definition of $K_n$, we have
\[
 L\!\left(-\frac{1}{z}\right)\left(-\frac{1}{z}-1\right)
 =\frac{L(z)(z+1)}{z^{s+2}}\qquad(z\in\F_q^*).
\]
Since $s+2$ is odd and the terms at zero in both sums vanish, we have
\[
 K_n=\sum_{z\in\F_q}\chi\bigl(L(z)z(z+1)\bigr).
\]
Thus the proof of Lemma~\ref{lem:felke-triples} gives
$\sum_{(u,v,w)\in\Omega}\chi(w)=K_n-1$.

To evaluate the other sum, recall that
\[
 u=\frac{1-t}{h},\qquad v=\frac{1+t}{h},\qquad
 w=\frac{h+1}{h},\qquad L(h)=Q(t),
\]
where $h\ne0,-1$ and $t\ne0,\pm1$.
By~\eqref{eq:frobenius-relation}, $L(h)^s=Q(t)^s=t^2L(h)$.
It follows that
\[
 uvw=\frac{(1-t^2)(h+1)}{h^3}
     =\frac{(h-h^3)(h+1)}{h^3L(h)}
     =\frac{(1-h)(h+1)^2}{h^2L(h)}.
\]
Since $L(h)=Q(t)\in U$, we have $\chi(uvw)=\chi(1-h)$.
For each $h\ne0,-1$, there are $1+\chi(L(h))$ choices of $t$.
The terms at $h=0$ and $h=-1$ in the sum over $\F_q$ below
are $1$ and $-2$, respectively. Therefore
\begin{align*}
 \sum_{(u,v,w)\in\Omega}\chi(uvw)
 &=\sum_{h\in\F_q\setminus\{0,-1\}}
       (1+\chi(L(h)))\chi(1-h)\\
 &=\sum_{h\in\F_q}(1+\chi(L(h)))\chi(1-h)+1\\
 &=1-K_n.
\end{align*}
Consequently, $|\Omega\cap U^3|=B$. Substituting this equality
into~\eqref{eq:omega-identity} gives $8B=q-5+2K_n$.
\end{proof}

\subsection{Evaluation of \texorpdfstring{$K_n$}{the character sum} by counting eighth powers in the quadratic extension}
\label{subsec:eighth-powers}

By~\eqref{eq:B-K}, it remains to evaluate $K_n$.
Fan~\cite[Theorem~6.13]{Fan2026} evaluated this sum by means of
a Dickson polynomial. We give a proof using the relative trace
from $\F_{q^2}$ to $\F_q$. We shall first show that the sum
$\mathcal C_{n,k}$ defined below is independent of $k$ whenever
$1\le k<n$ and $\gcd(k,n)=1$. We then show that
$2K_n+1=\mathcal C_{n,m}$. This allows us to replace $m$ by $1$
and to express $K_n$ in terms of the quadratic character sum $S_n$.

\begin{lem}\label{lem:C-invariance}
Let $n>1$ be odd, $q=3^n$, and let $\chi$ be the quadratic
character of $\F_q$ with $\chi(0)=0$. For each integer $k$ with
$1\le k<n$ and $\gcd(k,n)=1$, put
\[
 \mathcal C_{n,k}
 =\sum_{x\in\F_q}\chi\bigl((x^2+1)(x^{3^k+1}+1)\bigr).
\]
Let $R$ be the number of eighth powers $\tau\in\F_{q^2}^*$
satisfying $\tau+\tau^q=2$. Then
\[
 \mathcal C_{n,k}=8R-q-2=\mathcal C_{n,1}.
\]
\end{lem}
\nopagebreak[4]
\begin{proof}
We first count ordered pairs of elements of $\F_q$ and then express the
same count in terms of the relative trace. Since $n$ is odd,
$-1$ is a nonsquare in $\F_q$.
Thus $x^2+1\ne0$ for every $x\in\F_q$ and
\[
 \chi\bigl((x^2+1)(x^{3^k+1}+1)\bigr)
 =\chi\!\left((x^2+1)^2\frac{x^{3^k+1}+1}{x^2+1}\right)
 =\chi\!\left(\frac{x^{3^k+1}+1}{x^2+1}\right).
\]
For each fixed $x\in\F_q$, consider the equation
\begin{equation}\label{eq:C-square}
 x^{3^k+1}+1=y^2(x^2+1).
\end{equation}
By~\eqref{eq:square-root-count}, it has
$1+\chi\!\left(\frac{x^{3^k+1}+1}{x^2+1}\right)$ solutions $y\in\F_q$.
Summing over $x$, we obtain
\begin{align*}
 &\bigl|\{(x,y)\in\F_q^2:x^{3^k+1}+1=y^2(x^2+1)\}\bigr|\\
 &\qquad=\sum_{x\in\F_q}
   \left(1+\chi\!\left(\frac{x^{3^k+1}+1}{x^2+1}\right)\right)
   =q+\mathcal C_{n,k}.
\end{align*}
To obtain an equation symmetric in two variables, we replace
$y^2$ by $z^{3^k-1}$. This does not change the count. Indeed,
$\gcd(3^k-1,q-1)=3^{\gcd(k,n)}-1=2$, so both maps take the value
zero once and each nonzero square twice, and neither takes a
nonsquare value.
It follows that the number of solutions of~\eqref{eq:C-square}
equals the number of pairs $(x,z)\in\F_q^2$ satisfying
\begin{equation}\label{eq:C-power}
 x^{3^k+1}+1=z^{3^k-1}(x^2+1).
\end{equation}
The case $z=0$ gives no solution, since $3^k+1$ is even and $-1$ is a
nonsquare. The substitution
$\xi=\frac{x}{z}$, $\eta=\frac{1}{z}$ has inverse map
$(\xi,\eta)\mapsto(\frac{\xi}{\eta},\frac1\eta)$ and is a bijection on
$\F_q\times\F_q^*$. For $\eta\ne0$, it transforms
\eqref{eq:C-power} into
\begin{equation}\label{eq:Nk-equation}
 \xi^{3^k+1}+\eta^{3^k+1}=\xi^2+\eta^2.
\end{equation}
Let $\mathcal N_{n,k}$ denote the number of pairs
$(\xi,\eta)\in\F_q^2$ satisfying~\eqref{eq:Nk-equation}, now
allowing $\eta=0$.
When $\eta=0$, we have $\xi=0$ or $\xi^{3^k-1}=1$,
which gives three solutions. Consequently,
\begin{equation}\label{eq:C-N}
 q+\mathcal C_{n,k}=\mathcal N_{n,k}-3.
\end{equation}

The right-hand side of~\eqref{eq:Nk-equation} is a norm from
$\F_{q^2}$ to $\F_q$. To use this fact, write
$\F_{q^2}=\F_q(i)$, where $i^2=-1$.
Since $q\equiv3\pmod4$, we have $i\notin\F_q$ and $i^q=-i$. Write
\[
 \zeta=\xi+i\eta\in\F_{q^2},\qquad \overline{\zeta}=\zeta^q=\xi-i\eta.
\]
The map $(\xi,\eta)\mapsto\zeta$ is a bijection from $\F_q^2$
to $\F_{q^2}$. Moreover,
$\zeta\overline{\zeta}=\xi^2+\eta^2\ne0$ for $\zeta\ne0$.
For $\zeta\ne0$, we divide both sides of~\eqref{eq:Nk-equation}
by this norm. We can then express the left-hand side in terms
of the relative trace. The expression depends on the parity of $k$.

\smallskip
\noindent\textit{Case 1. $k$ is even.}
Then $i^{3^k}=i$ and
\[
 \zeta^{3^k}\overline{\zeta}+\overline{\zeta}^{\,3^k}\zeta
 =2(\xi^{3^k+1}+\eta^{3^k+1}).
\]
For $\zeta\ne0$, dividing by $\zeta\overline{\zeta}$ shows that
the equality in~\eqref{eq:Nk-equation} can be written equivalently as
\[
 \tau+\tau^q=2,\qquad \tau=\zeta^{e_k},\qquad e_k=3^k-1.
\]
Since $n$ is odd and $\gcd(k,n)=1$, we have $\gcd(k,2n)=2$.
Therefore
\[
 \gcd(e_k,q^2-1)=3^{\gcd(k,2n)}-1=8.
\]

\smallskip
\noindent\textit{Case 2. $k$ is odd.}
Now $i^{3^k}=-i$ and
\[
 \zeta^{3^k+1}+\overline{\zeta}^{\,3^k+1}=2(\xi^{3^k+1}+\eta^{3^k+1}).
\]
For $\zeta\ne0$, we divide by $\zeta\overline{\zeta}=\zeta^{q+1}$ and obtain
\[
 \tau+\tau^q=2,\qquad \tau=\zeta^{e_k},\qquad e_k=3^k-3^n.
\]
Since $n-k$ is even and $\gcd(n-k,n)=1$, we have $\gcd(n-k,2n)=2$.
Also, $\gcd(3^k,3^{2n}-1)=1$. Hence
\[
 \gcd(e_k,q^2-1)
 =\gcd(3^{n-k}-1,3^{2n}-1)=3^2-1=8.
\]

Thus the exponent $e_k$ depends on $k$, but in both cases
$\gcd(e_k,q^2-1)=8$. Since $\F_{q^2}^*$ is cyclic, the image of
$\zeta\mapsto\zeta^{e_k}$ is always the subgroup
$H=\{\zeta^8:\zeta\in\F_{q^2}^*\}$, and every element of $H$ has
exactly eight preimages. The trace condition is also the same in
both cases. Including the solution $(\xi,\eta)=(0,0)$, we obtain
\[
 \mathcal N_{n,k}=1+8\bigl|\{\tau\in H:\tau+\tau^q=2\}\bigr|=1+8R.
\]
Consequently, by~\eqref{eq:C-N},
\[
 \mathcal C_{n,k}=\mathcal N_{n,k}-3-q=8R-q-2.
\]
Since $H$ and the trace condition depend only on $q$, this proves
the assertion.
\end{proof}

We now apply Lemma~\ref{lem:C-invariance} with $k=m$. The relation
$s^2=3q$ enables us to express $K_n$ in terms of $\mathcal C_{n,m}$.

\begin{lem}\label{lem:K-evaluation}
Let $n>1$ be odd, $q=3^n$, $m=\frac{n+1}{2}$ and $s=3^m$.
Let $\chi$ be the quadratic character of $\F_q$ with $\chi(0)=0$
and put $S_n=\sum_{x\in\F_q}\chi(x^3+x^2-x)$. Then
\[
 K_n=\sum_{h\in\F_q}\chi\bigl((h^s+h)(h-1)\bigr)=S_n-1.
\]
\end{lem}
\nopagebreak[4]
\begin{proof}
\begingroup\allowdisplaybreaks[0]
Since $\chi(-1)=-1$, each pair $\{h,-h\}$ with $h\ne0$ contains
exactly one element $a$ of $U$, the other being $-a$. As $a$ runs
through $U$, these pairs partition $\F_q^*$. The term at $h=0$
vanishes. Using $L(-a)=-L(a)$ and $\chi(a)=1$, we get
\begin{align*}
 K_n
 &=\sum_{a\in U}\bigl(\chi(L(a)(a-1))+
                       \chi(L(-a)(-a-1))\bigr)\\
 &=\sum_{a\in U}\chi(a^{s-1}+1)
                  \bigl(\chi(a-1)+\chi(a+1)\bigr).
\end{align*}
\endgroup
By Lemma~\ref{lem:algebra}, the mapping $t\mapsto t^{s+1}$ from
$\F_q^*$ onto $U$ is two-to-one. Putting $a=t^{s+1}$ with $t\ne0$
and using~\eqref{eq:frobenius-relation}, we have $a^{s-1}=t^{s^2-1}=t^2$.
Since the two terms at $t=0$ cancel, we obtain
\begin{align*}
 2K_n
 &=\sum_{t\in\F_q^*}\chi(t^2+1)
       \bigl(\chi(t^{s+1}-1)+\chi(t^{s+1}+1)\bigr)\\
 &=\sum_{t\in\F_q}\chi\bigl((t^2+1)(t^{s+1}-1)\bigr)
   +\sum_{t\in\F_q}\chi\bigl((t^2+1)(t^{s+1}+1)\bigr)\\
 &=\sum_{t\in\F_q}\chi\bigl((t^2+1)(t^{s+1}-1)\bigr)
   +\mathcal C_{n,m}.
\end{align*}
Set $g_1(t)=(t^2+1)(t^{s+1}-1)$. For $t\ne0$,
\[
 g_1\!\left(\frac{1}{t}\right)=-\frac{g_1(t)}{t^{s+3}}.
\]
Since $s+3$ is even, $\chi(g_1\!\left(\frac{1}{t}\right))=-\chi(g_1(t))$.
Inversion permutes $\F_q^*$, and hence
\begin{align*}
 \sum_{t\in\F_q^*}\chi(g_1(t))
 &=\sum_{t\in\F_q^*}\chi\!\left(g_1\!\left(\frac1t\right)\right)\\
 &=-\sum_{t\in\F_q^*}\chi(g_1(t)).
\end{align*}
Thus the sum over $\F_q^*$ is zero, and
\[
 \sum_{t\in\F_q}\chi(g_1(t))=\chi(g_1(0))+0=-1.
\]
We have thus reduced $2K_n$ to $\mathcal C_{n,m}-1$.
Since $1\le m<n$ and $\gcd(m,n)=1$, Lemma~\ref{lem:C-invariance} gives
\begin{equation}\label{eq:K-Cone}
 2K_n=\mathcal C_{n,m}-1=\mathcal C_{n,1}-1.
\end{equation}

It remains to evaluate $\mathcal C_{n,1}$. Put $g_2(z)=(z+1)(z^2+1)$.
Since each $z\in\F_q$ has $1+\chi(z)$ preimages under $x\mapsto x^2$,
we have
\begin{align*}
 \mathcal C_{n,1}
 &=\sum_{x\in\F_q}\chi\bigl((x^2+1)(x^4+1)\bigr)\\*
 &=\sum_{z\in\F_q}(1+\chi(z))\chi(g_2(z))
  =\sum_{z\in\F_q}\chi(g_2(z))+\sum_{z\in\F_q}\chi(zg_2(z)).
\end{align*}
For the first sum, the substitution $h=z+1$ gives
\[
 \sum_{z\in\F_q}\chi(g_2(z))
 =\sum_{h\in\F_q}\chi\bigl(h(h^2+h-1)\bigr)=S_n.
\]
For the second sum, the term at zero vanishes. Putting $t=\frac1z$
for $z\in\F_q^*$, we have $zg_2(z)=\frac{g_2(t)}{t^4}$ and obtain
\begin{align*}
 \sum_{z\in\F_q}\chi(zg_2(z))
 &=\sum_{z\in\F_q^*}\chi(zg_2(z))
  =\sum_{t\in\F_q^*}\chi\!\left(\frac{g_2(t)}{t^4}\right)\\*
 &=\sum_{t\in\F_q^*}\chi(g_2(t))
  =\sum_{t\in\F_q}\chi(g_2(t))-\chi(g_2(0))\\*
 &=S_n-1.
\end{align*}
Here the last equality uses $g_2(0)=1$. Hence $\mathcal C_{n,1}=2S_n-1$.
Together with~\eqref{eq:K-Cone}, this proves the lemma.
\end{proof}

It now follows from Lemma~\ref{lem:C-invariance} that for every
$k$ with $1\le k<n$ and $\gcd(k,n)=1$,
\[
 \mathcal C_{n,k}=2S_n-1,\qquad R=\frac{q+2S_n+1}{8}.
\]
Together with~\eqref{eq:B-K} and~\eqref{eq:K-Cone}, these equalities
give
\[
 8B=q-5+2K_n=q-6+\mathcal C_{n,1}=8R-8.
\]
Hence, by Lemma~\ref{lem:K-evaluation},
\begin{equation}\label{eq:felke-triples}
 |\Omega\cap U^3|=B=R-1=\frac{q+2S_n-7}{8}.
\end{equation}

\subsection{The number of solutions of the system in four variables}
\label{subsec:quadruples}

We return to~\eqref{eq:felke-system}. We first count the solutions
with at least one zero coordinate. For the remaining solutions,
we distinguish three cases according to the number of coordinates
in $U$. The count in~\eqref{eq:felke-triples} will be used in Case~2.

\begin{Proposition}\label{prop:felke-count}
Let $q=3^n$ with $n\ge5$ odd, $s=3^{\frac{n+1}{2}}$ and
$Q(x)=x^{s+1}$. Let $\chi$ be the quadratic character of $\F_q$
with $\chi(0)=0$ and let $P(x)=\chi(x)Q(x)$. Denote by $N_4(P)$
the number of ordered quadruples $(x_1,x_2,x_3,x_4)\in\F_q^4$
satisfying
\[
 x_1+x_2+x_3+x_4=0,\qquad P(x_1)+P(x_2)+P(x_3)+P(x_4)=0.
\]
Let $U$ be the set of nonzero squares in $\F_q$ and let $B$ count
the triples $(u,v,w)\in U^3$ for which $u-v+w=1$ and
$Q(u)-Q(v)-Q(w)=1$. Then
\begin{equation}\label{eq:felke-count}
 N_4(P)=3q^2+q-3+4(q-1)B
       =\frac{7q^2+(2S_n-6)q-2S_n+1}{2},
\end{equation}
where $S_n=\sum_{x\in\F_q}\chi(x^3+x^2-x)$.
\end{Proposition}
\begin{proof}
Suppose first that $x_4=0$. If $x_3=0$, then $x_2=-x_1$,
which gives $q$ solutions. If $x_3\ne0$, put $t=-\frac{x_1}{x_3}$.
Then $x_2=-x_3(1-t)$, and the second equation becomes
\[
 P(t)+P(1-t)=1,\quad\text{or equivalently}\quad P(t)-P(t-1)=1.
\]
By Proposition~\ref{prop:derivative}, there are three choices
for $t$. Thus $q+3(q-1)=4q-3$ solutions have $x_4=0$.
For any two prescribed zero coordinates there are $q$ solutions,
and prescribing three zero coordinates forces all four to be zero.
By inclusion and exclusion, the number of solutions with at least
one zero coordinate is
\[
 \binom41(4q-3)-\binom42q+\binom43-1=10q-9.
\]
We now assume that $x_1x_2x_3x_4\ne0$. Since $\chi(-1)=-1$,
negating all four coordinates interchanges squares and nonsquares
and preserves both equations.

\smallskip
\noindent\emph{Case 1. Exactly two coordinates are squares.}
For a fixed choice of their positions, write the four coordinates
as $u,v,-w,-z$, where $u,v,w,z\in U$. Then
\[
 u+v=w+z,\qquad Q(u)+Q(v)=Q(w)+Q(z).
\]
Substituting $v=w+z-u$ in the second equation, we get
\[
\begin{aligned}
 0&=Q(u)+Q(w+z-u)-Q(w)-Q(z)\\
  &=(u-w)^s(u-z)+(u-w)(u-z)^s.
\end{aligned}
\]
By Lemma~\ref{lem:algebra}(iii), $u=w$ or $u=z$. Thus
$(w,z)=(u,v)$ or $(v,u)$, and both choices give solutions.
They coincide precisely when $u=v$. Since $|U|=\frac{q-1}{2}$,
the number of solutions in this case is
\[
 \binom42\bigl(2|U|^2-|U|\bigr)=3(q-1)(q-2).
\]

\smallskip
\noindent\emph{Case 2. Either one or three of the coordinates are squares.}
Suppose that $x_1,x_2,x_3\in U$ and $x_4=-z$ with $z\in U$.
For each $z\in U$, writing $(x_1,x_2,x_3)=z(u,v,w)$ gives
a bijection between these solutions and the triples in
$\Omega\cap U^3$. By~\eqref{eq:felke-triples}, there are
$B$ such triples. There are four choices for the position of the
nonsquare. Negating all the coordinates gives the same number of
solutions with one square. Thus this case contributes
$2\cdot4|U|B=4(q-1)B$ solutions.

\smallskip
\noindent\emph{Case 3. All four coordinates have the same quadratic character.}
We may assume that all four coordinates are squares. Then
$a=x_1+x_2=-(x_3+x_4)\ne0$ since $-1$ is a nonsquare. Write
\[
 x_1=-a(1+t),\quad x_2=-a(1-t),\quad
 x_3=a(1+r),\quad x_4=a(1-r).
\]
Taking the characters of $x_1x_2$ and $x_3x_4$ gives
$\chi(1-t^2)=\chi(1-r^2)=1$.
Since $Q(1+t)+Q(1-t)=-1-Q(t)$, the second equation
of~\eqref{eq:felke-system} reduces to $Q(t)+Q(r)=1$.
This contradicts Lemma~\ref{lem:felke-squares}.

Adding the above counts and using~\eqref{eq:felke-triples}, we get
\[
\begin{aligned}
 N_4(P)&=10q-9+3(q-1)(q-2)+4(q-1)B\\
       &=3q^2+q-3+\frac{(q-1)(q+2S_n-7)}{2}\\
       &=\frac{7q^2+(2S_n-6)q-2S_n+1}{2}.
\end{aligned}
\]
This completes the proof.
\end{proof}

\subsection{Determination of the differential spectra of the two permutations}
\label{subsec:spectrum}

\begin{proof}[Proof of Theorem~\ref{thm:felke}]
By Proposition~\ref{prop:derivative}, the only output difference
giving an odd number of solutions is $b=1$. Its contributions to
the zeroth, first and second moments are $1$, $3$ and $9$,
respectively. Removing these terms from~\eqref{prodspec} and the
identity in Lemma~\ref{lem:second-moment}, we obtain
\[
 \begin{cases}
 \omega_0(P)+\omega_2(P)+\omega_4(P)=q-1,\\
 2\omega_2(P)+4\omega_4(P)=q-3,\\
 4\omega_2(P)+16\omega_4(P)=\dfrac{N_4(P)-q^2}{q-1}-9.
 \end{cases}
\]
Subtracting twice the second equation from the third and applying
Proposition~\ref{prop:felke-count}, we obtain
\[
\begin{aligned}
 8\omega_4(P)
 &=\frac{N_4(P)-q^2}{q-1}-2q-3\\
 &=\frac{N_4(P)-(3q^2+q-3)}{q-1}
  =4B.
\end{aligned}
\]
It follows from~\eqref{eq:felke-triples} that
\begin{equation}\label{eq:fourth-frequency}
 \omega_4(P)=\frac{B}{2}=\frac{q+2S_n-7}{16}.
\end{equation}
By Lemma~\ref{lem:recurrence} and $q\ge3^5$, we have
\[
 q+2S_n-7\ge q-4\sqrt{q}-7>0.
\]
\begin{samepage}
Hence $\omega_4(P)>0$. Together with
Proposition~\ref{prop:derivative}, this gives $\delta_P=4$.
Substituting~\eqref{eq:fourth-frequency} into the first two
equations yields
\[
\begin{aligned}
 \omega_2(P)&=\frac{q-3}{2}-2\omega_4(P)=\frac{3q-2S_n-5}{8},\\
 \omega_0(P)&=q-1-\omega_2(P)-\omega_4(P)=\frac{9q+2S_n+1}{16}.
\end{aligned}
\]
Since $\Spec(G)=\Spec(P)$, this completes the proof.
\end{samepage}
\end{proof}

Table~\ref{tab:felke} gives the common differential spectrum of
$P$ and $G$ for $n=5,7,9,11,13$. The exponents of $G$ and $P$ are
denoted by $d'$ and $e$, respectively. We computed $S_n$ by
Lemma~\ref{lem:recurrence} and checked~\eqref{eq:felke-spectrum}
by direct enumeration for both permutations in each case.

\begin{table}[!htbp]
\centering
\caption{Differential spectra of Felke's power permutation and its inverse.}
\label{tab:felke}
\renewcommand{\arraystretch}{1.15}
\begin{tabular}{r|r|r|r|r|r|r|r|r}
\hline
$n$&$d'$&$e$&$S_n$&$\omega_0$&$\omega_1$&$\omega_2$&$\omega_3$&$\omega_4$\\\hline
5&13&149&2&137&0&90&1&15\\
7&1133&1175&86&1241&0&798&1&147\\
9&121&10085&$-190$&11048&0&7428&1&1206\\
11&88937&89303&$-394$&99596&0&66528&1&11022\\
13&1093&799349&2498&897119&0&597246&1&99957\\
\hline
\end{tabular}
\end{table}

\clearpage
\section{Applications to APN Power Functions over Finite Fields of Odd Characteristic}
\label{sec:spectrum}

\subsection{The differential spectra of two families of ternary APN power functions}
\label{subsec:consequences}

Let $n\ge5$ be odd, $q=3^n$ and $m=\frac{n+1}{2}$.
We have seen that the inverse $G$ of $P$ has the same differential
spectrum as $P$. We now consider the effect of multiplying $G(x)$
by $\chi(x)$. Since $\chi(x)=x^{\frac{q-1}{2}}$, this multiplication
interchanges the two conditions on $n$ in~\eqref{eq:swapped} and
gives the first of the following two families of ternary APN power
functions $F(x)=x^d$ over $\F_q$, where
\begin{equation}\label{apnexponent}
d\in
\begin{cases}
\left\{\dfrac{3^m-1}{2},\,
       \dfrac{3^{n+1}-1}{8}\right\},
    & \text{if } n\equiv 3\pmod 4,\\[9pt]
\left\{\dfrac{3^m-1}{2}+\dfrac{q-1}{2},\,
       \dfrac{3^{n+1}-1}{8}+\dfrac{q-1}{2}\right\},
    & \text{if } n\equiv 1\pmod 4.
\end{cases}
\end{equation}
In the notation of Budaghyan and Pal~\cite[Table~1]{BudaghyanPal2025},
the first exponents in the two rows give $C_8$ and $C_9$,
respectively. The second exponents give $C_{10}$ and $C_{11}$,
respectively.

Dobbertin et al.~\cite[Theorems~2.1 and~2.2]{Dobbertin2003}
showed that $\delta_F\le2$, and Leducq~\cite{Leducq2012} proved
that $\delta_F=2$ for odd $n\ge5$. See also~\cite{Yan2021} for
the $(-1)$-differential uniformity of ternary APN power functions.

Fan~\cite[Theorem~6.1]{Fan2026} determined the differential spectra
of $C_8$--$C_{11}$. Yan, Tang and Zhou~\cite[Sections~3 and~4]{YanTangZhou2026}
also determined the spectra of $C_{10}$ and $C_{11}$ by evaluating
character sums on a quartic curve.

We first consider $C_8$ and $C_9$. In counting the solutions
for $P$, we needed the triples $(u,v,w)\in\Omega$ with $u,v,w\in U$.
We now show that the triples with $u,v\in U$ and $\chi(w)=-1$
occur naturally in the corresponding count for $F$.

\begin{Proposition}\label{prop:apn-count}
Let $q=3^n$ with $n\ge5$ odd, $s=3^{\frac{n+1}{2}}$ and
$Q(x)=x^{s+1}$. Let $\chi$ be the quadratic character of $\F_q$
with $\chi(0)=0$. For $P(x)=\chi(x)Q(x)$ and $G=P^{-1}$, put
$F(x)=\chi(x)G(x)$. Let $N_4(F)$ be the number of ordered quadruples
$(x_1,x_2,x_3,x_4)\in\F_q^4$ satisfying
\[
 x_1-x_2+x_3-x_4=0,\qquad F(x_1)-F(x_2)+F(x_3)-F(x_4)=0.
\]
Let $U$ be the set of nonzero squares in $\F_q$ and let $B$ count
the triples $(u,v,w)\in U^3$ for which $u-v+w=1$ and
$Q(u)-Q(v)-Q(w)=1$. Then
\begin{equation}\label{eq:apn-count}
 N_4(F)=2q^2-q+4(q-1)B.
\end{equation}
\end{Proposition}
\begin{proof}
Write $F(x)=x^d$, where $d$ is the first exponent in the
corresponding row of~\eqref{apnexponent}.
Recall that $\beta(a,b)=a^sb+ab^s$ for $a,b\in\F_q$.
Since $P(x)=\chi(x)Q(x)$ preserves the quadratic character,
so does $G=P^{-1}$. Using $\chi(-1)=-1$ and $Q(-x)=Q(x)$, we have
\[
 F(x)\in U,\qquad x=\chi(x)Q(F(x))\qquad(x\in\F_q^*).
\]
In particular, $F(\pm Q(u))=u$ for $u\in U$.

The system~\eqref{fourveq} has two sets of solutions of the form
\[
 (a,a,b,b),\qquad (a,b,b,a),\qquad a,b\in\F_q.
\]
These sets have $q$ elements in common and account for $2q^2-q$
solutions.
They include all solutions with a zero coordinate. Indeed, by symmetry
we may assume $x_4=0$. If $x_3=0$, then $x_1=x_2$. Otherwise,
$z=\frac{x_1}{x_3}$ satisfies $F(z+1)-F(z)=1$.
Besides $0$, this equation has at most one solution since $F$ is APN.
Any nonzero solution $z$ would therefore satisfy $z^3=z$, as $z^3$
is also a solution. Neither $1$ nor $-1$ is a solution since $d$ is even.
Hence $x_1=0$ and $x_2=x_3$.

For a solution with $x_1x_2x_3x_4\ne0$, put
$y_i=\frac{x_i}{x_4}$ for $i=1,2,3$. Dividing the two equations
in~\eqref{fourveq} by $x_4$ and $x_4^d$, respectively, we get
\[
 \begin{cases}
  y_1-y_2+y_3=1,\\
  y_1^d-y_2^d+y_3^d=1,
 \end{cases}
 \qquad y_1,y_2,y_3\in\F_q^*.
\]
Let $\varepsilon_i=\chi(y_i)$ for $i=1,2,3$ and put
$(u,v,w)=(y_1^d,y_2^d,y_3^d)$. The above system becomes
\[
 \begin{cases}
  u-v+w=1,\\
  \varepsilon_1Q(u)-\varepsilon_2Q(v)+\varepsilon_3Q(w)=1,
 \end{cases}
 \qquad u,v,w\in U.
\]
Conversely, for fixed signs, we recover the triple uniquely by
putting $y_1=\varepsilon_1Q(u)$, $y_2=\varepsilon_2Q(v)$ and
$y_3=\varepsilon_3Q(w)$. Each choice of $x_4\in\F_q^*$ then gives
one quadruple with $x_i=x_4y_i$ for $i=1,2,3$.

We first consider the four cases in which an even number of the
signs are negative.
If all three signs are positive, substitution of $v=u+w-1$ gives
$\beta(u-1,w-1)=0$. Hence $u=1$ or $w=1$ by
Lemma~\ref{lem:algebra}(iii). For the signs $(1,-1,-1)$, substitution
of $w=v+1-u$ gives $\beta(u-1,v+1)=0$, whence $u=1$ since $-1\notin U$.
The case $(-1,-1,1)$ follows by interchanging $u$ and $w$.
All these solutions belong to one of the two sets counted above.
For the signs $(-1,1,-1)$, we would have
\[
 u+w=v+1,\qquad Q(u)+Q(w)+Q(v)+1=0.
\]
Let $a=u+w=v+1\ne0$. Write $(u,w)=-a(1+t,1-t)$ and
$(v,1)=-a(1+r,1-r)$. Then $Q(t)+Q(r)=1$ and
$\chi(1-t^2)=\chi(1-r^2)=1$, contrary to Lemma~\ref{lem:felke-squares}.

In the remaining cases, one of $x_1,x_2,x_3,x_4$ has quadratic
character opposite to that of the other three. There are four
choices for its position. They give equal counts, since we may
interchange $x_1$ and $x_3$, interchange $x_2$ and $x_4$, or
interchange the pairs $(x_1,x_3)$ and $(x_2,x_4)$.
When the exceptional coordinate is $x_3$, the signs are $(1,1,-1)$
and we obtain precisely~\eqref{eq:B-system}. For each such triple
there are $q-1$ choices for $x_4$. None of these quadruples belongs
to either of the two sets counted at the beginning of the proof.
Thus the four cases contribute $4(q-1)B$ additional solutions, which
proves~\eqref{eq:apn-count}.
\end{proof}

By Lemma~\ref{lem:equal-counts} and Propositions~\ref{prop:felke-count}
and~\ref{prop:apn-count},
the same term $4(q-1)B$ occurs in $N_4(P)$ and $N_4(F)$.
We next compare the contributions of this term to the two
differential spectra.

\newpage
\begin{samepage}
\begin{Corollary}\label{cor:apn-link}
Let $n\ge5$ be odd, $q=3^n$ and $m=\frac{n+1}{2}$.
Let $P(x)=x^{\frac{q-1}{2}+3^m+1}$ and $G=P^{-1}$ over $\F_q$.
Let $F(x)=x^d$ be one of the APN power functions in~\eqref{apnexponent},
where $d$ is either $\frac{3^m-1}{2}$ or $\frac{3^{n+1}-1}{8}$ when
$n\equiv3\pmod4$, and either $\frac{3^m-1}{2}+\frac{q-1}{2}$ or
$\frac{3^{n+1}-1}{8}+\frac{q-1}{2}$ when $n\equiv1\pmod4$.
For $f\in\{F,P,G\}$, let $\omega_i(f)$ denote the number of
$b\in\F_q$ for which $f(x+1)-f(x)=b$ has exactly $i$ solutions
in $\F_q$. Then
\begin{equation}\label{eq:felke-link}
 \omega_2(F)=4\omega_4(P)=4\omega_4(G).
\end{equation}
\nopagebreak[4]
Let $\chi$ be the quadratic character of $\F_q$ with $\chi(0)=0$
and put $S_n=\sum_{x\in\F_q}\chi(x^3+x^2-x)$. The normalized
differential spectrum of $F$ is
\begin{equation}\label{eq:main-spectrum}
 \Spec(F)=\left[\frac{q+2S_n-7}{4},\,
                \frac{q-2S_n+7}{2},\,
                \frac{q+2S_n-7}{4}\right].
\end{equation}
\end{Corollary}
\end{samepage}
\nopagebreak[4]
\begin{proof}
Suppose first that $F$ belongs to $C_8$ or $C_9$. Since $F$ is APN,
subtracting its first moment from its second moment leaves
$(2^2-2)\omega_2(F)$. For $P$, we subtract twice the first moment
from the second. By Proposition~\ref{prop:derivative}, the only
terms left are $(3^2-2\cdot3)\omega_3(P)=3$ and
$(4^2-2\cdot4)\omega_4(P)=8\omega_4(P)$. Thus, by
Lemma~\ref{lem:second-moment}, \eqref{eq:apn-count}
and~\eqref{eq:felke-count}, we obtain
\[
\begin{aligned}
 2\omega_2(F)
 &=\frac{N_4(F)-q^2}{q-1}-q
  =\frac{N_4(F)-(2q^2-q)}{q-1}=4B,\\
 8\omega_4(P)
 &=\frac{N_4(P)-q^2}{q-1}-2q-3
  =\frac{N_4(P)-(3q^2+q-3)}{q-1}=4B.
\end{aligned}
\]
Hence $\omega_2(F)=4\omega_4(P)$, independently of the value of $B$.

For $C_{10}$ and $C_{11}$, we use the fact that the two families
in~\eqref{apnexponent} have the same differential spectrum over
$\F_q$ by~\cite[Theorem~6.1]{Fan2026}. In the notation of that
theorem, $t_n=-S_n$, as is seen by putting $X=x-1$ in
$(X+1)(X^2+1)$. The spectrum of the second family also follows
from~\cite[Theorem~4.3]{YanTangZhou2026}, where $\Gamma_{3,n}=S_n$.
Thus the same relation holds for the second family.

Since $\Spec(P)=\Spec(G)$, we obtain~\eqref{eq:felke-link}.
As $F$ is APN, we have $\omega_0(F)=\omega_2(F)$ and
$\omega_1(F)=q-2\omega_2(F)$ by~\eqref{prodspec}.
Now~\eqref{eq:main-spectrum} follows from Theorem~\ref{thm:felke}.
\end{proof}

\begin{Remark}\label{rem:B-trace}
For $F$ in $C_8$ or $C_9$, Fan~\cite[Proposition~6.10]{Fan2026}
counts the values of $b$ for which $F(x+1)-F(x)=b$ has two
distinct solutions. He obtains $\omega_2(F)=2M_s$, where
$s=3^{\frac{n+1}{2}}$ and $M_s$ counts the pairs $(z,w)\in\F_q^2$
satisfying the conditions below. In the proof of
Corollary~\ref{cor:apn-link}, the count of ordered quadruples in
Proposition~\ref{prop:apn-count} gives $\omega_2(F)=2B$.

The equality $B=M_s$ can also be seen directly. Put $Q(x)=x^{s+1}$
and let $U$ be the set of nonzero squares in $\F_q$.
Let $(a,b,c)$ be one of the $B$ solutions of~\eqref{eq:B-system} in $U^3$.
If $c=1$, the first equation gives $a=b$, contradicting the second.
Putting
\[
 z=\frac{a}{c-1},\qquad w=\frac{c+1}{1-c},
\]
we have $w+1=\frac{1}{c-1}$ and
\[
 (a,b,c)=\left(\frac{z}{w+1},\frac{z+1}{w+1},\frac{w-1}{w+1}\right).
\]
Multiplying the second equation of~\eqref{eq:B-system} by $Q(w+1)$
gives $Q(z)-Q(z+1)=Q(w-1)+Q(w+1)$. Hence the equation and the
conditions $a,b,c\in U$ become
\[
 z^s+z=w^{s+1},\qquad
 \chi(z)=\chi(z+1)=\chi(w-1)=\chi(w+1)\in\{1,-1\}.
\]
Conversely, these conditions imply $w+1\ne0$, and the above
expressions for $a,b,c$ give the inverse substitution. Thus $B=M_s$.

Fan~\cite[Section~6.5]{Fan2026} evaluates
$K_n=\sum_{h\in\F_q}\chi((h^s+h)(h-1))$ using a Dickson polynomial.
In Section~\ref{subsec:eighth-powers}, we count the eighth powers
in $\F_{q^2}^*$ with relative trace $2$ over $\F_q$. Denoting
their number by $R$, we obtain
\[
 \frac{\omega_2(F)}{2}=2\omega_4(P)=B=R-1.
\]
The value of $B$ in~\eqref{eq:felke-triples} agrees
with~\cite[Proposition~6.20]{Fan2026}.
\end{Remark}

There is also a direct connection between the second APN family
and another power permutation. For $C_{10}$ and $C_{11}$, Yan, Tang and
Zhou~\cite[Section~5]{YanTangZhou2026} obtained
$\omega_2(F)=4\omega_4(f)$ for $f(x)=x^{\frac{q+7}{2}}$.
In this case $F(x)=\chi(x)f^{-1}(x)$, just as $F(x)=\chi(x)P^{-1}(x)$
for $C_8$ and $C_9$. By Theorem~\ref{thm:felke}
and~\cite[Theorem~5.4]{YanTangZhou2026}, $P$ and $f$ have the same
differential spectrum. For every odd $n\ge5$, these two permutations
are CCZ-inequivalent by~\cite[Proposition~5.6(d)]{YanTangZhou2026}.

\subsection{Differential spectra of fifteen classes of APN power functions}
\label{subsec:catalogue}

We now compare the spectra in~\eqref{eq:main-spectrum} with those
of the other classes of APN power functions listed
in~\cite[Table~1]{BudaghyanPal2025}. In this subsection, let
$F(x)=x^d$ be an APN power function over $\F_q$, where $q=p^n$
and $p$ is an odd prime. Helleseth, Rong and Sandberg~\cite{Helleseth1999}
constructed several families of APN power functions in 1999 and
tabulated examples over small fields.
Some of these examples were later extended to infinite families
by Dobbertin et al.~\cite{Dobbertin2003}, Zha and
Wang~\cite{ZhaWang2010,ZhaWang2011} and Leducq~\cite{Leducq2012}.
We use the notation $C_1,\ldots,C_{15}$ of Budaghyan and
Pal~\cite[Table~1]{BudaghyanPal2025}.

Over a field of even order, all APN power functions have the
same differential spectrum~\cite[Proposition~1]{Yan2019}.
In odd characteristic, the spectrum may depend on $d$.
For odd $d$, we have $D_1F(x)=D_1F(-x-1)$. Since $F$ is APN and
$x\mapsto-x-1$ has exactly one fixed point, we obtain
\[
 \Spec(F)=\left[\frac{q-1}{2},\,1,\,\frac{q-1}{2}\right]
\]
as in~\cite{YanMesnagerTan2024}. This gives the spectra of
$C_1$, $C_2$, $C_6$, $C_{13}$, $C_{14}$ and $C_{15}$.

For $C_3$, Yan, Mesnager and Tan~\cite{YanMesnagerTan2024} determined
the second moment of the differential spectrum by counting the
solutions of~\eqref{fourveq}. Tan and Yan~\cite{TanYan2023} used
the same method for $C_4$ and $C_5$ when $p>3$.
Xia et al.~\cite{Xia2026} studied the derivative equation directly
and also treated the case $p=3$. For $C_7$ and $C_{12}$, the spectra
follow from the results of Xia et al.~\cite{Xia2020} and
Koo et al.~\cite[Theorems~3.1 and~3.2]{KooMay2026}, respectively.

For $q=3^n$ with $n\ge5$ odd, the numerical results of Koo et
al.~\cite[Table~1, note~(i)]{Koo2026} suggested that the
functions in $C_8$--$C_{11}$ have the same differential spectrum
as $x^{\frac{q-3}{2}}$ in $C_3$ over the same field. Indeed, in
characteristic three, both $x(x^2+4x-1)$ and
$x(x^2-2x+5)$ in the formula for $C_3$ given in~\cite{YanMesnagerTan2024}
reduce to $x^3+x^2-x$. Since $\chi(5)=\chi(-1)=-1$, the
formula for $C_3$ agrees with~\eqref{eq:main-spectrum}.

Table~\ref{tab:apn-catalogue} summarizes the differential spectra
of the fifteen classes. For $C_{11}$, the second term of the exponent
is $\frac{q-1}{2}$. With the denominator $4$ printed
in~\cite[Table~1]{BudaghyanPal2025}, the exponent would not be
an integer for $n\equiv1\pmod4$.

\begin{table}[p]
\centering
\caption{Differential spectra of the fifteen classes of APN power functions in odd characteristic listed in~\cite[Table~1]{BudaghyanPal2025}}
\label{tab:apn-catalogue}
\small
\setlength{\tabcolsep}{3.5pt}
\renewcommand{\arraystretch}{1.68}
\begin{tabular}{@{}>{\raggedright\arraybackslash}p{0.65cm}>{\centering\arraybackslash}p{4.85cm}>{\raggedright\arraybackslash}p{3.6cm}>{\raggedright\arraybackslash}p{5.8cm}@{}}
\hline
ID&Exponent $d$&Conditions&$[\omega_0,\omega_1,\omega_2]$ and references\\\hline
$C_1$&$3$&$p>3$&$\left[\frac{q-1}{2},1,\frac{q-1}{2}\right]$~\cite{YanMesnagerTan2024}\\
$C_2$&$q-2$&$q\equiv2\pmod3$&$\left[\frac{q-1}{2},1,\frac{q-1}{2}\right]$~\cite{YanMesnagerTan2024}\\
$C_3$&$\displaystyle\frac{q-3}{2}$&$p\equiv3,7\pmod{20}$;
 $n$ odd; $q>7$, $q\ne27$&$\left[\frac{q+\Lambda_q-7}{4},\frac{q-\Lambda_q+7}{2},\frac{q+\Lambda_q-7}{4}\right]$~\cite{YanMesnagerTan2024}\\
$C_4$&$\displaystyle\frac{q+1}{4}+\frac{q-1}{2}$&$q\equiv3\pmod8$;
 $q>3$&$\left[\frac{5q-27-\Gamma_q}{16},\frac{3q+27+\Gamma_q}{8},\frac{5q-27-\Gamma_q}{16}\right]$\newline if $p>3$~\cite{TanYan2023,Xia2026};\newline $\left[\frac{q-3}{2},3,\frac{q-3}{2}\right]$ if $p=3$~\cite{Choi2013,Xia2026}\\
$C_5$&$\displaystyle\frac{q+1}{4}$&$q\equiv7\pmod8$;
 $q>7$&$\left[\frac{5q-27-\Gamma_q}{16},\frac{3q+27+\Gamma_q}{8},\frac{5q-27-\Gamma_q}{16}\right]$\newline \cite{TanYan2023,Xia2026}\\
$C_6$&$p^m+2$&$n=2m$; $m\ge1$;
 $p^m\equiv1\pmod3$&$\left[\frac{q-1}{2},1,\frac{q-1}{2}\right]$~\cite{Man2022}\\
$C_7$&$3^n-3$&$p=3$; $n>1$ odd&$\left[\frac{q-3}{2},3,\frac{q-3}{2}\right]$~\cite{Xia2020,Yan2022}\\
$\boldsymbol{C_8}$&$\displaystyle\frac{3^{\frac{n+1}{2}}-1}{2}$&$p=3$;
 $n\equiv3\pmod4$, $n>3$&$\left[\frac{q+2S_n-7}{4},\frac{q-2S_n+7}{2},\frac{q+2S_n-7}{4}\right]$\newline \cite[Theorem~6.1]{Fan2026}\\
$\boldsymbol{C_9}$&$\displaystyle\frac{3^{\frac{n+1}{2}}-1}{2}+\frac{3^n-1}{2}$&$p=3$;
 $n\equiv1\pmod4$, $n>1$&$\left[\frac{q+2S_n-7}{4},\frac{q-2S_n+7}{2},\frac{q+2S_n-7}{4}\right]$\newline \cite[Theorem~6.1]{Fan2026}\\
$\boldsymbol{C_{10}}$&$\displaystyle\frac{3^{n+1}-1}{8}$&$p=3$;
 $n\equiv3\pmod4$, $n>3$&$\left[\frac{q+2S_n-7}{4},\frac{q-2S_n+7}{2},\frac{q+2S_n-7}{4}\right]$\newline \cite[Theorem~6.1]{Fan2026}\\
$\boldsymbol{C_{11}}$&$\displaystyle\frac{3^{n+1}-1}{8}+\frac{3^n-1}{2}$&$p=3$;
 $n\equiv1\pmod4$, $n>1$&$\left[\frac{q+2S_n-7}{4},\frac{q-2S_n+7}{2},\frac{q+2S_n-7}{4}\right]$\newline \cite[Theorem~6.1]{Fan2026}\\
$C_{12}$&$\displaystyle\frac{3^{n+1}-1}{3^{\frac{n+1}{2^\ell}}+1}$&$p=3$; $\ell\ge1$;
 $n\equiv-1\pmod{2^\ell}$, $n>1$&$\left[\frac{q-3}{2},3,\frac{q-3}{2}\right]$~\cite[Theorem~3.2]{KooMay2026}\\
$C_{13}$&$\displaystyle\frac{5^k+1}{2}$&$p=5$; $k\ge1$;
 $\gcd(2n,k)=1$&$\left[\frac{q-1}{2},1,\frac{q-1}{2}\right]$~\cite{Choi2013}\\
$C_{14}$&$\displaystyle\frac{5^n-1}{4}+\frac{5^{\frac{n+1}{2}}-1}{2}$&$p=5$;
 $n$ odd&$\left[\frac{q-1}{2},1,\frac{q-1}{2}\right]$~\cite{YanMesnagerTan2024}\\[4pt]
$C_{15}$&$\displaystyle\frac{5^{n+1}-1}{2\bigl(5^{\frac{n+1}{2^\ell}}+1\bigr)}
 +\frac{5^n-1}{4}$&$p=5$; $\ell\ge2$;
 $n\equiv-1\pmod{2^\ell}$&$\left[\frac{q-1}{2},1,\frac{q-1}{2}\right]$~\cite{YanMesnagerTan2024}\\
\hline
\end{tabular}

\par\smallskip
\begin{minipage}{\textwidth}
\footnotesize
Here $S_n$ is defined in~\eqref{eq:S-definition}, $\chi$ denotes the
quadratic character of $\F_q$ with $\chi(0)=0$, and
\[
\begin{aligned}
 \Lambda_q&=\sum_{x\in\F_q}\chi\bigl(x(x^2+4x-1)\bigr)
          +\sum_{x\in\F_q}\chi\bigl(x(x^2-2x+5)\bigr),\\
 \Gamma_q&=2\sum_{x\in\F_q}\chi\bigl(x(x-1)(x+2)\bigr)
          -\sum_{x\in\F_q}\chi\bigl(x(x-1)(x+3)\bigr).
\end{aligned}
\]
\end{minipage}
\end{table}
\clearpage

\section{Conclusion}\label{sec:conclusion}

In this paper, we have determined the differential spectrum of
Felke's permutation $P$ and its inverse over $\F_q$, where $q=3^n$
and $n\ge5$ is odd. In particular, the derivative equation of $P$ has
exactly four solutions for $\frac{q+2S_n-7}{16}$ values of the output
difference when the input difference is $1$. This number is positive
for all such $n$, so the differential uniformity is always $4$.

In evaluating $N_4(P)$, we reduced the case of three squares and
one nonsquare to the determination of $|\Omega\cap U^3|$.
For the APN power function $F(x)=\chi(x)P^{-1}(x)$, the corresponding
count $B$ is obtained by requiring the third coordinate of a triple
in $\Omega$ to be a nonsquare while keeping the first two coordinates
in $U$. We proved that these two restrictions give the same number
of triples.
Comparing the second moments then gives
$\omega_2(F)=4\omega_4(P)$.
The equality of the spectra of the two APN families
in~\eqref{apnexponent} extends this relation to the second family.

We evaluated $B$ by counting eighth powers of relative trace $2$
in $\F_{q^2}^*$. Each such power has exactly eight preimages for
every admissible $k$. This allows us to replace $k=m$ by $k=1$ in
$\mathcal C_{n,k}$ and to express both spectra in terms of $S_n$.
Thus the recurrence in Lemma~\ref{lem:recurrence} suffices to compute
all the frequencies. For an APN power function $F$ over a finite
field of odd characteristic, suppose that $x\mapsto\chi(x)F(x)$
is a permutation. It would be interesting to determine under what
conditions the two functions satisfy a similar relation between
their differential spectra.

\newcommand{\BIBdecl}{\setlength{\itemsep}{2pt plus1pt minus1pt}}

\end{document}